\documentclass[fleqn,10pt]{JLA_article}

\usepackage[english]{babel}
\usepackage{booktabs}
\usepackage{graphicx}
\usepackage{float}
\usepackage{pgfplots}
\pgfplotsset{compat=1.17}
\usepackage{hyperref}
\usepackage{multirow}
\hypersetup{hidelinks,colorlinks,breaklinks=true,urlcolor=color2,citecolor=color1,linkcolor=color1,bookmarksopen=false,pdftitle={Examining Temporality in Self-Regulated Writing Relative to Learners' Own Pace},pdfauthor={Conrad Borchers, Onur Ramazan, Tongguang Li, Xinyu Li, Mladen Rakovic, Dragan Gasevic}} 

\PaperTitle{Examining Temporality in Self-Regulated Writing Relative to Learners' Own Pace}

\Authors{Conrad Borchers\textsuperscript{1}, Onur Ramazan\textsuperscript{2}, Tongguang Li\textsuperscript{3}, Xinyu Li\textsuperscript{4}, Mladen Rakovi\'{c}\textsuperscript{5}, Dragan Ga\v{s}evi\'{c}\textsuperscript{6}}
\affiliation{Corresponding author \textsuperscript{1}Email: \href{mailto:c.borchers@vanderbilt.edu}{c.borchers@vanderbilt.edu}. Address: Peabody College and College of Connected Computing, Vanderbilt University, 230 Appleton Place, Nashville, TN 37203, USA. ORCID iD: \url{https://orcid.org/0000-0003-3437-8979}}
\affiliation{\textsuperscript{2}Email: \href{mailto:oramazan@hku.hk}{oramazan@hku.hk}. Address: The University of Hong Kong, Pok Fu Lam, Hong Kong Island, Hong Kong. ORCID iD: \url{https://orcid.org/0000-0002-0805-7103}}
\affiliation{\textsuperscript{3}Email: \href{mailto:tongguang.li@monash.edu}{tongguang.li@monash.edu}. Address: Department of Data Science and AI, Faculty of Information Technology, Monash University, Clayton, VIC 3800, Australia. ORCID iD: \url{https://orcid.org/0000-0003-4616-5268}}
\affiliation{\textsuperscript{4}Email: \href{mailto:xinyu.li1@monash.edu}{xinyu.li1@monash.edu}. Address: Department of Data Science and AI, Faculty of Information Technology, Monash University, Clayton, VIC 3800, Australia. ORCID iD: \url{https://orcid.org/0000-0003-2681-4451}}
\affiliation{\textsuperscript{5}Email: \href{mailto:mladen.rakovic@monash.edu}{mladen.rakovic@monash.edu}. Address: Department of Data Science and AI, Faculty of Information Technology, Monash University, Clayton, VIC 3800, Australia. ORCID iD: \url{https://orcid.org/0000-0002-1413-1103}}
\affiliation{\textsuperscript{6}Email: \href{mailto:dgasevic@hku.hk}{dgasevic@hku.hk}. Address: Faculty of Education and School of Computing and Data Science, The University of Hong Kong, Pok Fu Lam, Hong Kong Island, Hong Kong. ORCID iD: \url{https://orcid.org/0000-0001-9265-1908}}


\Submitted{TBD}
\Accepted{TBD}
\Published{TBD}

\Volume{TBD}
\Number{TBD}
\Pages{TBD-TBD}
\Doi{TBD}
 
\Notesname{Notes for Practice}
\note{In these writing traces, writer-relative pace was locally structured across the ordered episode sequence with the strongest continuity across one to two subsequent episodes.}
\note{Consider timing and process evidence from several recent episodes when designing adaptive support.}
\note{Interpret episode duration alongside evidence of text production, revision, and source use.}

\Abstract{
Passage-of-time measures in learning analytics typically summarize how long learners engage in an activity. Such measures collapse within-session temporal variation, leaving unclear whether periods of unusually fast or slow activity are isolated or persist across an unfolding writing process. To address this limitation, we proposed \textit{writer-relative pace}, a learner-relative representation of passage of time based on episode duration relative to the learner’s typical pace. We examined 3,360 writing episodes from 407 learners, identified from trace data using writing-process labels grounded in self-regulated learning theory. Log episode duration was standardized within learner, and observed episode sequences were compared with within-session random-order benchmarks. We then tested whether similar pace tended to persist across nearby episodes after accounting for ordered writing-process patterns and session position. Adjacent episodes and episodes two positions apart were significantly closer in writer-relative pace than expected under random ordering (8.3\% and 6.6\%, respectively). Both effects remained significant after adjustment, with weaker evidence at longer lags. These findings extend passage-of-time analytics from accumulated duration toward short-term variation in individual writing pace. The short temporal horizon also suggests that adaptive systems should consider recent deviations in a learner’s pace together with process and performance evidence, beyond total time-on-task or one slow episode.
}

\begin{document}

\flushbottom
\maketitle
\thispagestyle{fancy}

\section{Introduction}

Writing based on multiple sources is a common academic task in which learners repeatedly generate and revise text, consult sources, and monitor source comprehension as well as evolving text relative to task demands \parencite{flower1981cognitive,rakovic2022srwms}. These activities unfold at different rates and in different orders, making multi-source writing a useful task for examining how learners regulate learning over time \parencite{zimmerman1997becoming,rakovic2022using}. Models of self-regulated learning (SRL) provide a theoretical lens for understanding how learners coordinate these cognitive and metacognitive activities throughout the task \parencite{zimmerman1997becoming,rakovic2022srwms,winne1998studying}. Interpreting trace events requires considering the observed activity, its order, timing, and duration \parencite{winne2017learning,saint2020trace}.  
Temporal learning analytics has progressively developed methods for representing these characteristics of process data. Early work distinguished between \textit{order in time}, which concerns the sequence in which events occur, and \textit{passage of time}, which concerns the duration and spacing of those events \parencite{knight2017time}. Reviews of temporal SRL research subsequently highlighted sequence, order, and temporality as central concerns for process analytics \parencite{Saint2022Temporal}. CTAM4SRL organized temporal analysis methods around these complementary temporal dimensions \parencite{Nath2024CTAM}, while recent time-series approaches represent order and passage of time jointly when studying SRL patterns \parencite{Alghamdi2025TimeSeries}.

Distinguishing passage of time from order in time matters for trace-based measurement because the two capture different aspects of how activity unfolds \parencite{knight2017time}. Passage of time is often reduced to total time-on-task or the average duration of logged activities or process episodes \parencite{Kovanovic2015Time}. Such measures are useful, but their interpretation can be ambiguous \parencite{pelanek2024leveraging}. Longer time can reflect persistence, planning, revision, difficulty, distraction, or stable individual differences in pace \parencite{conijn2019understanding,revesz2019exploring}. Time-on-task estimates also depend on event semantics and segmentation decisions \parencite{Kovanovic2015Time,Rotelli2023Moodle}. A duration measure therefore should not be labeled as effort simply because a learner spent more time \parencite{conijn2019understanding,revesz2019exploring}. Work on response-time propensities in problem solving similarly motivates interpreting observed time relative to expected duration \parencite{borchers2026effortpropensities}. Aggregate duration and interval-level production measures do not directly estimate how long deviations in episode duration persist across successive episodes. This distinction matters because the same total time can arise from different within-task patterns, while adaptive support depends on identifying when learners may need support during the task rather than only how long they have been working \parencite{li2023analytics}.

To capture the within-learner temporal structure obscured by aggregate time measures, the present study examined whether variations in writing pace showed \textit{local dependence}: whether a faster- or slower-than-usual writing episode tended to be followed by nearby episodes with similar pace rather than occurring independently. We identified writing episodes from trace data using theoretically grounded SRL process labels previously applied to multi-source writing \parencite{rakovic2022using}, preserving the temporal organization emphasized in trace-based SRL research \parencite{saint2020trace}. Because raw duration reflects both local changes in activity and stable individual differences in working speed \parencite{goldhammer2015measuring}, we expressed each episode relative to that learner’s typical pace and termed this measure \textit{writer-relative pace}. We then compared the observed within-session sequence with random permutations of the same writer-relative pace values within each learner-session. The permutations therefore preserved each learner-session's exact set of learner-relative pace values while removing only their temporal ordering. This design estimated how far similarity in writer-relative pace extended across successive episodes beyond what would be expected under random order. Estimating this horizon informs the selection of temporal windows for SRL analysis by showing how much information recent pace carries about subsequent activity.
We ask two research questions:

\begin{enumerate}
    \item \textbf{RQ1:} How far does local dependence in writer-relative pace extend across successive writing episodes?
    \item \textbf{RQ2:} Does this local temporal dependence remain after accounting for ordered writing-process patterns and position within the session?
\end{enumerate}

The study makes three contributions. First, it operationalizes order and passage of time together at the episode level without equating elapsed time with effort. Second, it estimates how far temporal dependence in writer-relative pace extends by comparing the observed sequence with shuffled versions of the same episodes within each learner-session. Third, it shows that temporal dependence is short-range, with the strongest evidence at lags 1 and 2 and weaker evidence at longer lags.

\section{Related Work}

\subsection{Order and passage of time in temporal SRL analytics}

Temporal SRL research has moved beyond frequency counts to examine how processes unfold. Saint et al.'s review identified temporality, sequence, and order as central to valid process analytics \parencite{Saint2022Temporal}. CTAM4SRL combined visualization, network analysis, and pattern mining to capture passage of time and event order, revealing differences in learners' SRL strategies during a reading-writing task \parencite{Nath2024CTAM}. \textcite{Alghamdi2025TimeSeries} used time-series analysis of SRL processes and cognitive and metacognitive engagement to identify distinct temporal strategies in multi-source writing.

Using ordered network analysis, \textcite{Zhao2025Ordered} showed that sequential transitions among COPES-based SRL processes \parencite{winne1998studying} were associated with performance in different temporal blocks of a reading-writing task. We examined how rapidly dependence in writer-relative pace decreases across successive episodes.

Estimating how rapidly writer-relative pace loses dependence as episodes become farther apart complements methods built around larger windows or temporal blocks. For research on multi-source writing, this horizon indicates whether pace fluctuations behave as isolated moments or as short runs of activity that persist across successive writing episodes. If elapsed duration is later included in an adaptive model, an analyst also needs to know whether one event, several nearby events, or a broad session average contains the relevant temporal information. Estimating this horizon is therefore a measurement step that precedes stronger claims about regulation or intervention timing.

\subsection{Elapsed time is observable, but its meaning is ambiguous}

Time is of high relevance to learning analytics because most digital environments record timestamps automatically. However, elapsed-time measures are still conditional on logging design and segmentation decisions. Kovanovi\'c and colleagues showed that alternative time-on-task estimation procedures can change learning-analytics findings \parencite{Kovanovic2015Time}. Rotelli and Monreale documented further problems caused by event-log semantics, including whether an event timestamp marks the beginning or end of an action \parencite{Rotelli2023Moodle}.

Keystroke-logging research examines writing fluency through pauses, bursts, and variation in text production across intervals \parencite{baaijen2012keystroke,vanwaes2015fluency}. Copy tasks provide individual typing baselines \parencite{vanwaes2021typing}, and recurrence analysis characterizes recurring patterns in inter-keystroke timing \parencite{haake2024global}. We estimated the number of successive writing episodes over which deviations from a writer's typical episode duration persist during multi-source writing.

Interpreting elapsed time is a separate problem from measuring time in learning analytics. Trace measures capture observable actions whereas cognitive and metacognitive processes are only partially observable \parencite{winne2017learning}. Comparisons between trace and think-aloud measures show that the two channels are not interchangeable \parencite{Fan2023Fuller}. In writing, long duration might accompany assembling information, translating ideas, rereading, revision, uncertainty or inactivity. Short duration might indicate efficient production or shallow engagement. We therefore refer to \textit{writer-relative pace} as a descriptive timing signal: slower-than-usual does not mean greater effort and faster-than-usual does not mean disengagement.

\subsection{Writing traces as ordered SRL process data}

Writing tasks provide a useful setting for temporal SRL analysis because production, source use, and regulation recur throughout the task. Prior learning analytics research has modeled sequential patterns in student writing rather than treating the written product as an unordered endpoint \parencite{Iqbal2024Writing}. In the present data, process labels grounded in COPES \autocite{winne1998studying}, a model of SRL that distinguishes conditions, operations, products, evaluations, and standards, identify writing operations such as rehearsing, assembling, and translating \autocite{rakovic2022srwms}.

The present study used theoretically grounded SRL process labels to define and describe writing episodes and to account for common within-episode process-order patterns. We tested whether temporal dependence in duration remained after accounting for differences across these process patterns. Episode duration alone does not identify a cognitive process.

\section{Method}

\subsection{Study context and data}

The study used trace data from a browser-based multi-source writing environment instrumented to record writing-related actions and map them to the processes of the COPES model of SRL \autocite{winne1998studying}. The analytic sample comprised 407 sessions from 407 secondary school learners in Grades 7--10 (Table~\ref{tab:demographics}) across classroom-based deployments in Australia, Brazil, China, India and the United Arab Emirates. We identified learners using unique usernames and retained 407 of 616 writers who produced at least five valid writing episodes. The 209 excluded writers had one to four valid episodes. The threshold provides at least four adjacent episode pairs per writer and reduces instability in within-writer standardization. We checked the sensitivity of our results to minimum thresholds of three and seven valid episodes (Section~\ref{sec:robustnessresults}).

\begin{table}[htbp]
\centering
\caption{Demographic characteristics of the analytic sample
($N = 407$; age in years: $M = 13.29$,
$SD = 1.00$).}
\label{tab:demographics}
\begin{tabular}{lr lr lr}
\toprule
\textbf{Country} & \textbf{\textit{n} (\%)} &
\textbf{Gender} & \textbf{\textit{n} (\%)} &
\textbf{Grade} & \textbf{\textit{n} (\%)} \\
\midrule
Australia & 54 (13.3) &
Male & 174 (42.8) &
7 & 139 (34.2) \\
Brazil & 52 (12.8) &
Female & 221 (54.3) &
8 & 168 (41.3) \\
China & 150 (36.9) &
Other / not listed & 12 (2.9) &
9 & 84 (20.6) \\
India & 62 (15.2) &
& &
10 & 16 (3.9) \\
UAE & 89 (21.9) &
& & & \\
\bottomrule
\end{tabular}
\end{table}

Students completed the 45-minute task in the regular language of instruction at their participating schools: Chinese, using simplified Chinese script, in China; Portuguese in Brazil; and English in Australia, India, and the United Arab Emirates. In the task, students read multiple source materials about artificial intelligence and the future of medicine and wrote an essay explaining how AI may affect medicine in the near future. The writing environment included source navigation, task instructions, a scoring rubric, annotation tools, a planner, a timer, an annotation search panel and an essay editor. It also delivered adaptive, AI-generated scaffolds designed to support SRL and writing by prompting students to review the task requirements, check their work against the rubric, draw on relevant information from the reading materials, and develop original ideas based on their understanding of the topic. Before the 45-minute writing task, students completed a brief text- and animation-based training module introducing the learning environment and demonstrating how to use its tools. Ethics approval, school permission, parental consent, and student assent were obtained according to local requirements at each site.

\subsection{COPES-grounded writing episode construction}

\begin{figure*}[!t]
\centering
\includegraphics[width=.85\textwidth,
  trim={0 0 0 2cm},
  clip]{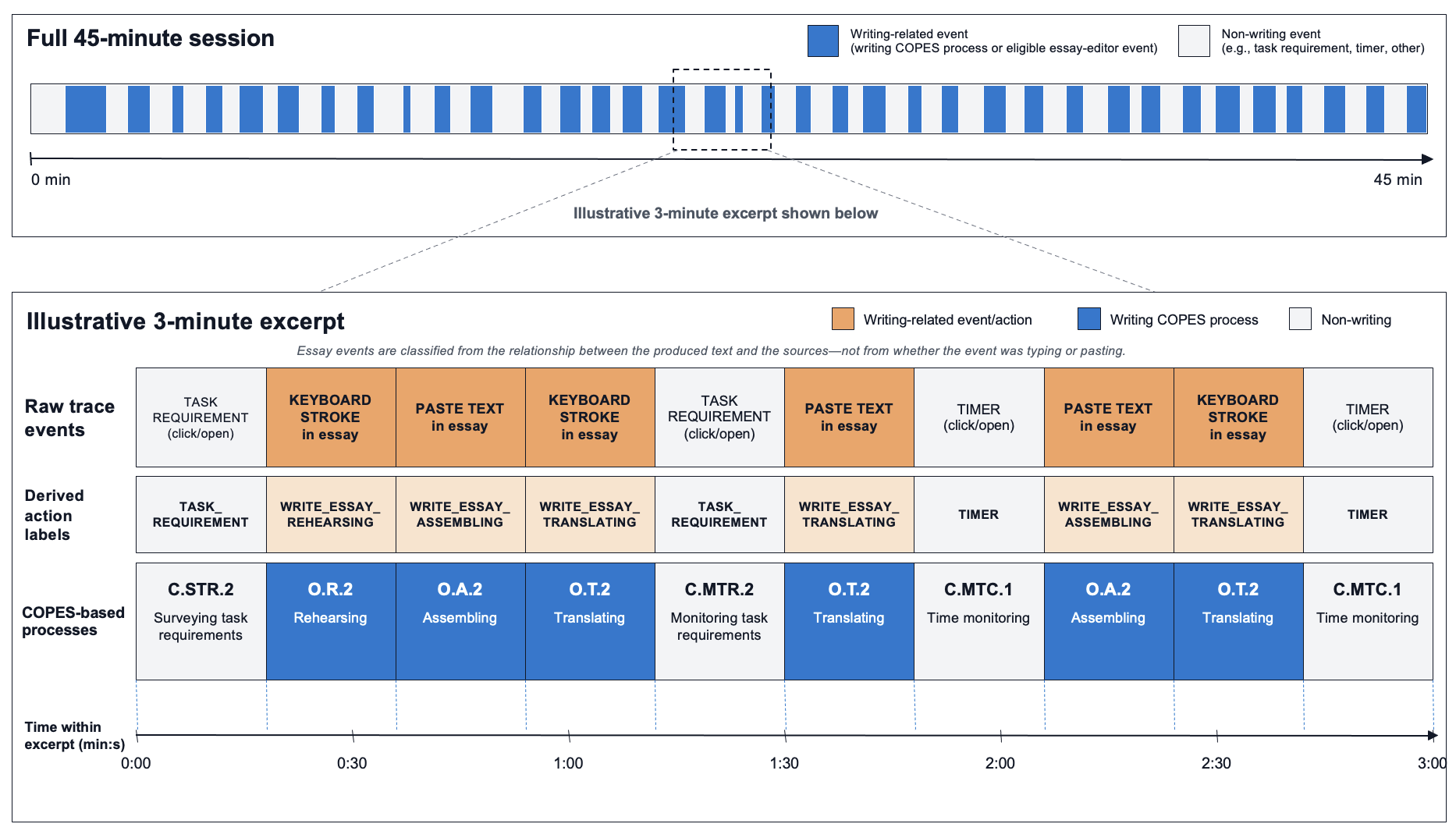}
\caption{Event-to-process mapping for writing-episode construction.
The upper panel shows a 45-minute session, and the lower panel
illustrates the mapping of trace events to learning actions and
COPES-based processes over three minutes.
Non-writing events separate writing episodes.
Orange indicates writing events and actions, blue indicates
COPES-based writing processes, and gray indicates non-writing activity.}
\label{fig:writing_episodes}
\end{figure*}

We aggregated the raw event stream into contiguous writing episodes before modeling temporal variation in writing pace. Figure~\ref{fig:writing_episodes} illustrates the event-to-process mapping and segmentation logic used to construct these episodes. The raw trace contained time-ordered events from multiple sources, including writing actions, task-monitoring actions, and timer interactions. Before segmentation, we removed 450 events with negative elapsed time and 55 events outside the session window. We retained short and zero-duration event rows before segmentation so that brief events could contribute to episode boundaries and process sequences rather than being removed before episodes were defined.

Writing-related rows were identified using COPES process labels and lower-level essay-editor actions. COPES writing rows included events labeled as Writing and writing subprocesses from the operational process library. Unrecognized essay-editor actions (including typing, paste, focus, selection and style-change events) that occurred within otherwise continuous writing were retained as bridge events so they did not split a writing episode artificially. Episodes made only of bridge events and containing no COPES writing row were excluded from the primary analysis. Unclassified paste events were treated as bridge events, and the process labels served as observable proxies for writing operations.
Complete definitions of the action and COPES-based SRL process libraries are provided in the \href{https://osf.io/sxd7v/overview}{\textbf{supplementary appendix}}.

A writing episode was defined as a contiguous block of writing-related rows within a learner-session. An episode began with a shift from a non-writing event to a writing-related event, continued across consecutive writing-related events and ended when the next event was non-writing or the session ended. Non-writing events therefore separated otherwise adjacent periods of writing activity into distinct episodes. For example, in Figure~\ref{fig:writing_episodes}, the consecutive rehearsing, assembling, and translating rows would form one episode, whereas the subsequent translating row would begin a new episode because the intervening task-monitoring row is non-writing. These boundaries do not necessarily coincide with sentences or bursts of typing.

For each resulting episode, elapsed duration was calculated as the difference between the timestamp of the first included event and the timestamp of the final included event. We also retained the ordered sequence of COPES-based writing processes and descriptive information about the events comprising the episode. This aggregation preserved both passage of time (episode duration) and order in time (the sequence of writing processes and episodes across the session). After we excluded episodes with non-positive durations, episodes outside session boundaries and episodes longer than their session, 3,933 valid episodes remained across 616 writers. The five-episode threshold excluded 573 episodes from 209 writers, yielding 3,360 episodes from 407 writers. Learners contributed a median of 8 episodes, and median episode duration was 72.6 seconds (IQR: 16.1--168.5). Episodes contained a mix of single and multiple COPES writing-process families. The most common patterns were T (translating; 37.5\%), R (rehearsing; 22.7\%), A (assembling; 11.2\%), T$>$R (5.2\%) and R$>$T (4.7\%).  

\subsection{Passage of time: writer-relative episode duration}

Raw episode duration mixes within-learner changes with stable differences in how quickly learners write. We computed writer-relative pace ($z$) by log-transforming episode duration, subtracting each learner's mean log duration, and dividing by their standard deviation of log duration. Positive $z$ values indicate slower-than-usual episodes and negative values indicate faster-than-usual episodes. The measure describes episode duration relative to each writer's typical duration.

\subsection{Order in time: lagged episode dependence}
Within each learner-session, the retained episodes were sorted by their observed episode index. For lag $k$ from 1 through 5, we formed pairs of episodes separated by $k$ positions. The primary statistic was the mean absolute distance in writer-relative pace:
\begin{equation}
D_k = \frac{1}{N_k}\sum_{(t,t-k)} |z_t-z_{t-k}|,
\label{eq:distance}
\end{equation}
where $N_k$ is the number of valid lag-$k$ pairs. Smaller $D_k$ values indicate that nearby episodes are more similar in passage-of-time information. The mean is calculated across episode pairs.
We evaluated $D_k$ against 5,000 permutations of episode order within each learner-session. We shuffled pace values across episode positions within each learner-session, preserving the observed values and the number of episodes without generating alternative process sequences. If episode durations had no local temporal dependence, neighboring episodes would be no more similar in the observed order than in the shuffled sequences. The one-sided randomization test asked whether observed lagged distance was smaller than expected under random order. We adjusted the five lag tests using Holm's procedure. This null is preferable to testing a conventional lag correlation against zero because within-learner centering of short finite sequences constrains the reference correlation under random order.

\subsection{Robustness: ordered process patterns and session position}
RQ2 tested whether lag dependence survived two alternative explanations. First, episodes containing different ordered COPES writing-process sequences may differ in duration. We refer to each distinct within-episode sequence of process families as a \textit{process pattern}. We derived this pattern by retaining O.R, O.A and O.T writing labels, mapping them to R, A and T, and collapsing consecutive repeats. For example, T$>$R$>$T remained an ordered three-family pattern. Exact patterns observed in at least 20 episodes were retained as separate categories while rarer patterns were pooled as Other.

Second, writer-relative pace changed systematically as sessions progressed, decreasing with normalized session position, $b=-0.293$, $SE=0.061$, $p<.001$. This indicates faster-than-usual episodes later in the session on average. We computed normalized session position as elapsed time at episode onset divided by session duration. Therefore, we regressed writer-relative pace on process-order category and session position, retained the residuals and re-standardized those residuals within learner. We then repeated the same 5,000 within-session order permutations on this adjusted pace measure. As a sensitivity check, we repeated the adjustment when exact process patterns had to appear at least 10, 20, 30 or 50 times before receiving their own category.
We also repeated the lag analysis with minimum thresholds of three and seven valid episodes. We ran an exploratory check asking whether simple two-family process sequences differed by direction, such as R$>$T versus T$>$R. These directional comparisons did not show reliable duration differences and are reported only as a diagnostic.

\section{Results}

\subsection{RQ1: Passage-of-time dependence is short-range}

Table~\ref{tab:lagresults} compares the observed lagged distance in writer-relative pace with the within-session random-order benchmark. Adjacent episodes had an observed mean absolute distance of 1.026 within-writer standard deviation units compared with a permutation mean of 1.120, corresponding to an 8.3\% smaller distance than expected under random ordering ($p_{\mathrm{Holm}}=.001$). Episodes two positions apart were 6.6\% closer (observed distance 1.044 vs.\ permutation mean 1.117, $p_{\mathrm{Holm}}=.001$).
The pattern weakened quickly as episodes became farther apart in the sequence. At lag 3, observed distance was 2.7\% lower than the permutation mean ($p_{\mathrm{Holm}}=.045$). Lags 4 and 5 showed no evidence that episodes were more similar than expected under random ordering. The strongest effects occurred at lags 1 and 2.

\begin{table}[htpb]
\caption{Writer-relative duration across ordered episode lags compared with 5,000 within-session order permutations.}
\centering
\small
\begin{tabular}{rrrrrr}
\toprule
Lag & Pairs & Observed $D_k$ & Permuted $D_k$ & Closer & $p_{\mathrm{Holm}}$ \\
\midrule
1 & 2,953 & 1.026 & 1.120 & 8.3\% & .001 \\
2 & 2,546 & 1.044 & 1.117 & 6.6\% & .001 \\
3 & 2,139 & 1.084 & 1.113 & 2.7\% & .045 \\
4 & 1,732 & 1.094 & 1.108 & 1.2\% & .370 \\
5 & 1,325 & 1.118 & 1.100 & $-1.7$\% & .845 \\
\bottomrule
\end{tabular}
\label{tab:lagresults}
\end{table}

\subsection{RQ2: The pattern remains after accounting for process order and session position}
\label{sec:robustnessresults}

Local dependence in writer-relative pace remained after accounting for process patterns and session position. After residualizing writer-relative pace for process-order category and session position, adjacent episodes remained 7.7\% closer than the random-order benchmark ($p_{\mathrm{Holm}}=.001$). Lag-2 episodes remained 5.3\% closer ($p_{\mathrm{Holm}}=.001$). A smaller lag-3 effect was also observed after adjustment, with episodes 3.0\% closer than expected under random ordering ($p_{\mathrm{Holm}}=.020$). Lag 4 did not survive Holm adjustment ($p_{\mathrm{Holm}}=.078$) and lag 5 showed no evidence of local similarity.

\begin{figure}[t]
\centering
\begin{tikzpicture}
\begin{axis}[width=.75\linewidth,height=4.2cm,xlabel={Episode lag},ylabel={Closer (\%)},xtick={1,2,3,4,5},ymin=-3,ymax=10,legend style={font=\scriptsize,at={(.98,.98)},anchor=north east},tick label style={font=\scriptsize},label style={font=\small},grid=major]
\addplot+[mark=*,black] coordinates {(1,8.3)(2,6.6)(3,2.7)(4,1.2)(5,-1.7)};
\addlegendentry{Unadjusted}
\addplot+[mark=square*,red] coordinates {(1,7.7)(2,5.3)(3,3.0)(4,2.4)(5,-0.9)};
\addlegendentry{Adjusted}
\end{axis}
\end{tikzpicture}
\caption{Percentage reduction in lagged pace distance relative to within-session random ordering. Positive values indicate that episodes at the observed lag are more similar in passage-of-time information than expected under random order.}
\label{fig:orderpassage}
\end{figure}
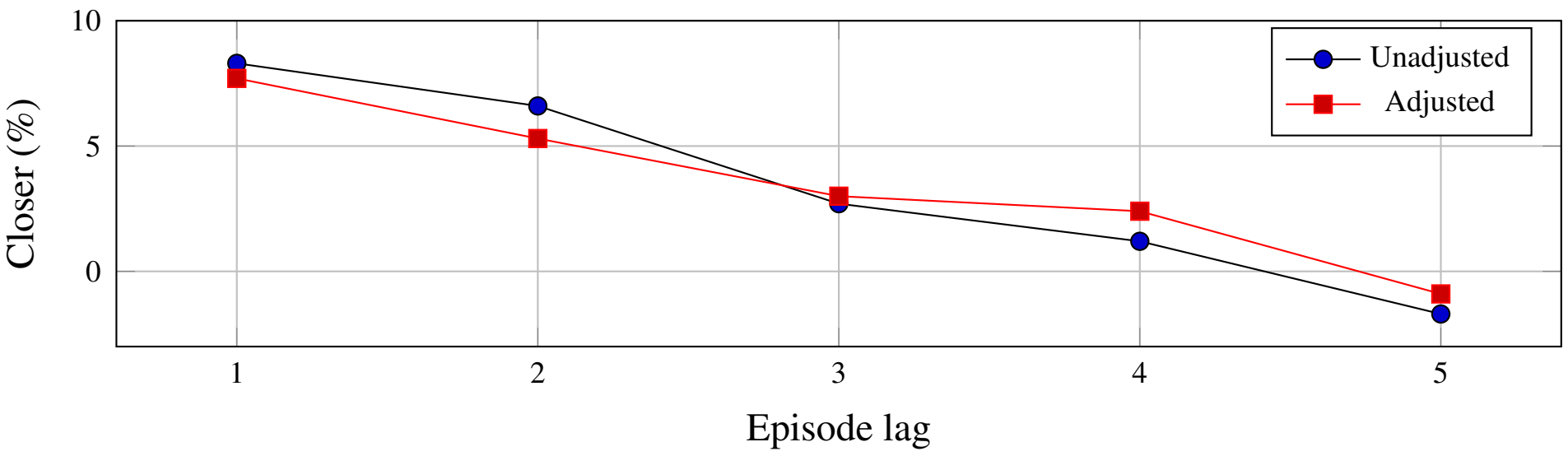

The result was stable to alternative thresholds for pooling rare process-order patterns. When the minimum frequency for retaining an exact process pattern varied from 10 to 50 episodes, effects at lags 1 and 2 remained significant ($p_{\mathrm{Holm}}=.001$) in every specification. Lag 3 also remained significant after adjustment across these specifications with Holm-adjusted $p$ values ranging from .012 to .023.
Figure~\ref{fig:orderpassage} shows the decline in local similarity across lags. With minimum thresholds of three and seven episodes, adjusted lag-1 effects were 7.5\% and 8.4\%, and lag-2 effects were 4.7\% and 7.1\% (all $p_{\mathrm{Holm}}=.001$). Longer-lag findings varied across thresholds. Exploratory directional comparisons did not identify a simple process-order explanation for duration. For example, R$>$T and T$>$R episodes did not differ reliably after accounting for learner, episode event counts, bridge events and session position ($p=.122$). The corresponding R$>$A versus A$>$R and A$>$T versus T$>$A contrasts were also nonsignificant. Therefore, we do not interpret the lag pattern as evidence that any specific ordering of writing operations produces slowing.

\section{Discussion}

\subsection{Interpretation and Implications}

The results show that writer-relative episode duration was locally structured within the ordered writing sequence. Nearby episodes were more similar in pace than expected under random within-session ordering, but this dependence decayed over a short horizon. The strongest evidence appeared at lags 1 and 2 (RQ1), with smaller lag-3 effects before and after adjustment. The robustness analyses showed that short-range dependence remained after adjustment for common COPES process patterns and session position (RQ2). Methodologically, these findings extend temporal SRL analytics in three ways. First, rather than characterizing passage of time through session-level totals, averages, or broader temporal trajectories, the analysis estimates how long similarities in episode duration persist across ordered writing activity. Second, local temporal dependence remained beyond the modeled effects of common writing-process sequences and session position. Third, the findings identify the temporal unit at which passage-of-time information was most informative in these data: a short sequence of one to two nearby episodes. This provides an empirical basis for selecting temporal windows when integrating order and passage of time in process-oriented SRL analytics \parencite{Nath2024CTAM,Alghamdi2025TimeSeries}.

In multi-source writing, a long episode might reflect sustained revision, difficulty formulating ideas, or a pause in text production. Our distance measure captures similarity in duration but does not separately test persistence of faster- and slower-than-usual episodes. These directions may have different cognitive and regulatory meanings. For research on SRL in multi-source writing, the findings add evidence that within-learner pace fluctuations are not independent from one writing episode to the next. Instead, nearby writing episodes tend to have similar writer-relative durations, even after accounting for common process patterns and session position. This suggests that studies of writing regulation should examine local temporal context rather than treating each episode as isolated or collapsing timing to a session average. The horizon, measured in episode positions, provides a starting point for testing whether short runs of pace deviation coincide with source consultation, revision quality, task difficulty, help seeking, or later performance. Such work is needed before assigning psychological meaning to the timing signal. Elapsed duration alone does not establish effort, productive struggle, or disengagement, and future effort-related measures should combine pace with evidence about process, task demand, activity, and performance \parencite{Fan2023Fuller}.

For instruction and teacher-facing analytics, the results argue against interpreting either one slow episode or total time-on-task as sufficient evidence that a learner needs help. Adaptive support systems should consider a short recent sequence of writer-relative pace together with evidence about what the learner is doing and how the work is progressing. Repeated slowdowns accompanied by stalled production, repeated source checking, or weak performance might warrant a different response from repeated slowdowns during substantive revision. Such signals could support a teacher check-in or a reflective prompt. Real-time use would require a baseline estimated from prior observations. This aligns with adaptive-support work that combines recent behavioral evidence with process detections \parencite{Li2025Adaptive}.

\subsection{Limitations and Future Directions}

The episode definition sets the temporal unit of analysis. Our estimates describe writers with at least five valid episodes and may not generalize to writers with fewer, longer episodes. Another defensible segmentation scheme could produce a different number and duration of episodes, so future work should test whether the estimated lag horizon is robust to alternative episode definitions. Retaining short raw events before segmentation preserved their role in sequence construction, but the resulting episodes depended on the COPES writing definition and bridge-event rules. The process-order adjustment was also coarse. It captured common ordered R, A, and T family runs but not the semantic demand of the text, source complexity, revision quality or the exact content being transformed. The merged source export did not contain a validated local text-change measure for this analysis. Future work should test whether the timing dependence remains after adding measures of local task demand and active production. The mechanisms underlying this temporal dependence require further investigation. Direct measures of effort, uncertainty, cognitive load or productive struggle are needed before timing deviations receive those interpretations. The present study also does not test learning outcomes or an intervention. A subsequent study should examine whether the short timing horizon improves prediction or timing of support when combined with SRL process information. Finally, the analytic sample was derived from a multi-site writing dataset with heterogeneous deployment contexts. Temporal dependence may vary across sites, languages, and instructional contexts.
In conclusion, writer-relative pace showed the strongest local dependence across one to two subsequent writing episodes. The finding supports integrating short-horizon timing with process and task evidence to inform learner modeling and adaptive support.

\section*{Acknowledgments}
\addcontentsline{toc}{section}{Acknowledgments}
This research was supported in part by the Jacobs Foundation (CELLA 2 CERES) and the Australian Research Council (DP220101209 and DP240100069).

\phantomsection
\printbibliography

\end{document}